\documentclass[11pt,reprint,english,aps,superscriptaddress,prc,showpacs,letter,longbibliography]{revtex4-1}

\usepackage[     bookmarks,
                 bookmarksopen = true,
                 bookmarksnumbered = true,
                 linktocpage,
                 colorlinks = true,
                 linkcolor = blue,
                 urlcolor  = blue,
                 citecolor = blue,
                 anchorcolor = green,
                 hyperindex = true,
                 hyperfigures]
        {hyperref} 
        
\usepackage{subcaption} 
\usepackage{ragged2e}
\usepackage{graphicx}% Include figure files
\usepackage{dcolumn}% Align table columns on decimal point
\usepackage{bm}% bold math
\usepackage{float}
\usepackage{amsmath}
\usepackage{amssymb}
\usepackage{color}
\usepackage{graphicx}
\definecolor{dgreen}{cmyk}{1.,0.,1.,0.2}        % dark green
\definecolor{orange}{cmyk}{0.,0.353,1.,0.}    % orange

\newcommand\sect[1]{\section{#1}}

\begin{document}
%\preprint{APS/123-QED}

%\title{Evaluating Generative Models for Strongly Correlated Point Cloud in Nucleus}

\title{Sampling correlated nucleons in $^{16}$O with flow matching generative model}

\author{Jia-Nan Lu}
\affiliation{Key Laboratory of Quark and Lepton Physics (MOE) \& Institute of Particle Physics, Central China Normal University, Wuhan 430079, China}
\affiliation{Artificial Intelligence and Computational Physics Research Center, Central China Normal University, Wuhan 430079, China}

\author{Yu-Jing Huang}
\affiliation{Key Laboratory of Quark and Lepton Physics (MOE) \& Institute of Particle Physics, Central China Normal University, Wuhan 430079, China}
\affiliation{Artificial Intelligence and Computational Physics Research Center, Central China Normal University, Wuhan 430079, China}

\author{Long-Gang Pang}
\email[]{lgpang@ccnu.edu.cn}
\affiliation{Key Laboratory of Quark and Lepton Physics (MOE) \& Institute of Particle Physics, Central China Normal University, Wuhan 430079, China}
\affiliation{Artificial Intelligence and Computational Physics Research Center, Central China Normal University, Wuhan 430079, China}

\author{Kai Zhou}
\email[]{zhoukai@cuhk.edu.cn}
\affiliation{School of Science and Engineering, The Chinese University of Hong Kong (Shenzhen), 
Shenzhen, Guangdong, 518172, China}
\affiliation{School of Artificial Intelligence, The Chinese University of Hong Kong (Shenzhen), 
Shenzhen, Guangdong, 518172, China}
% \author{Xin-Nian Wang}
% \email[]{xnwang@ccnu.edu.cn}
% \affiliation{Key Laboratory of Quark and Lepton Physics (MOE) \& Institute of Particle Physics, Central China Normal University, Wuhan 430079, China}
% \affiliation{Artificial Intelligence and Computational Physics Research Center, Central China Normal University, Wuhan 430079, China}

\begin{abstract}
Correlated nucleon configurations are needed to describe the fluctuating geometry of nuclear collisions. 
Generative models have demonstrated potential in accelerating Monte Carlo sampling for physical simulations, yet their capability to handle strongly correlated point cloud data, such as atomic nuclei structures, remains unclear, which directly affects their reliability in nuclear physics simulations. Taking the oxygen-16 nucleus as an example, this paper systematically evaluates the performance of generative models—including normalizing flows, diffusion models, and flow matching(FM)—in learning nuclear structures. To construct suitable training data, we developed a Monte Carlo sampler that extracts and reproduces the two- and three-body correlation structures of VMC-based ab initio configurations. By analyzing the single-nucleon distributions, two-nucleon relative-distance densities, and three-nucleon midpoint densities, we find that conventional models face difficulties in precisely reproducing short-range correlations among nucleons. In contrast, Transformer-based flow-matching models are able to effectively capture the underlying patterns of nucleon correlations. The study indicates that the choice of neural network architecture is crucial: the attention mechanism in Transformers provides a key pathway for modeling two-body and three-body correlations. Using the optimized generative model, we achieved a sampling speed improvement of approximately 32 times for nucleon positions. This offers a more efficient solution for Monte Carlo simulations of high-energy nuclear collisions and holds promise for advancing subsequent Bayesian analysis and refined quantitative estimation.
\end{abstract}
\maketitle

%==============================================================================================
%====================================  Introduction  ==========================================
%==============================================================================================
%==============================================================================================
%====================================  Introduction  ==========================================
%==============================================================================================
\sect{Introduction}
Physically meaningful many-body data provide a stringent benchmark for evaluating generative models, since a faithful generative sampler should reproduce not only the overall data distribution but also the correlations and constraints that encode the underlying physics. In high-energy physics, generative models for calorimeter simulation and collider-event generation have therefore been evaluated using physically motivated observables, including shower-shape observables~\cite{Paganini:2017dwg}, correlations among shower observables~\cite{Khattak:2021ndw}, and event-level conservation constraints~\cite{Araz:2024bom}. Correlated nuclear configurations provide a complementary setting in which this physical fidelity can be tested at the level of many-body spatial distributions.

Such correlations are physically relevant because correlated nuclear configurations have been incorporated into Monte Carlo models of nuclear collisions~\cite{Alvioli:2009ab,Broniowski:2010jd,Blaizot:2014wba,Huang:2025uvc}, and connections between nuclear many-body densities and final-state particle correlations have been established within specific collision frameworks~\cite{Giacalone:2023hwk}. A generative model intended to sample nuclear initial configurations should therefore preserve not only the one-body density of the reference distribution, but also its two- and higher-body correlation structure. In particular, short-range nucleon-nucleon correlations generate nontrivial pair structures that are absent when nucleon positions are sampled independently from a one-body density ~\cite{Hen:2016kwk,Feldmeier:2011qy,Dalal:2022zkg}.
%cannot be captured by an independent-particle description 

Ab initio nuclear calculations provide a natural source of correlated configurations with these properties. Variational Monte Carlo (VMC) wave functions can encode
single-nucleon distributions and two- and three-body correlations, as well as cluster structures in selected light nuclei~\cite{Carlson:2014vla,Lonardoni:2017hgs}.
These features make VMC configurations useful not only as nuclear-structure inputs, but also as physical reference ensembles%physically motivated point-cloud datasets 
for assessing whether a generative model preserves many-body correlations. 
At the same time, direct ab initio sampling with realistic correlations is computationally costly. 
A generative model that learns these distributions faithfully could therefore serve both as a fast sampler and as a quantitative probe of how well different architectures capture genuine many-body correlations.

Generative modeling provides a framework for learning and sampling complex probability distributions in nuclear and high-energy physics~\cite{He:2023zin,Zhou:2023pti}. Common approaches include normalizing flows, which construct invertible transformations between probability distributions~\cite{Rezende:2015ocs,Papamakarios:2019fms}. Diffusion and score-based models generate data by learning the reverse of a gradual noising process~\cite{Ho:2020epu,Song:2020hus}. More recently, flow matching has provided a flexible framework for training continuous normalizing flows by fitting a time-dependent velocity field that transports a simple distribution toward the reference distribution~\cite{Lipman:2023hef}. These methods have been applied to configuration sampling in statistical many-body systems and phase-transition studies~\cite{Ma:2023zfj, Wang:2020hji}, scalar-field theories on the lattice~\cite{Zhou:2018ill,Wang:2023exq} and lattice gauge theory~\cite{Kanwar:2020xzo,Zhu:2025pmw}, as well as the generation of Euclidean paths in quantum mechanics~\cite{Chen:2022ytr}. Stochastic path samplers have also been developed directly from the lattice action, without reference configurations~\cite{Chen:2026bqw}. The reproduction of correlations beyond Gaussian fluctuations of generative diffusion models has been examined through higher-order correlations in lattice field theory~\cite{Aarts:2024rsl}.

In high-energy nuclear physics, generative models have been applied to heavy-ion collision simulations and detector responses. 
Diffusion models have been used to generate final-state particle spectra conditioned on fluctuating initial conditions together with shear viscosity~\cite{Sun:2024lgo} and to simulate whole-event calorimeter responses~\cite{Torbunov:2024iki}. Flow matching has also been applied to generate marginal hadron spectra from jet-induced hydrodynamic response~\cite{Wu:2026pdi}.
Generative models have been widely applied to calorimeter shower generation and detector-response modeling~\cite{Paganini:2017dwg,Erdmann:2018jxd,deOliveira:2017rwa,Buss:2025cyw,Paganini:2017hrr,Ratnikov:2020dcm,Buhmann:2020pmy,Khattak:2021ndw,Krause:2021ilc,Krause:2021wez,Buhmann:2023bwk,Mikuni:2022xry,Mikuni:2023tqg,Kobylianskii:2024ijw,FaucciGiannelli:2023fow,ATLAS:2021pzo,Mijovic:2025tru}.
At the individual-particle level, point-cloud diffusion models generate hadronic final states as sets of particle momenta and species, retaining the particle-level information needed to evaluate event observables~\cite{OmanaKuttan:2024mwr,OmanaKuttan:2025qjj}.
Recent Point-Edge Transformer diffusion models have also been evaluated using single-particle distributions, collective-flow observables, and jet observables in O--O and Pb--Pb collisions~\cite{Sadek:2026fkr}.
More broadly, particle-cloud generation has been explored using permutation-equivariant adversarial networks such as EPiC-GAN~\cite{Buhmann:2023pmh} and diffusion models such as PC-JeDi, PC-Droid, and Fast Point Cloud Diffusion~\cite{Leigh:2023toe,Leigh:2023zle,Mikuni:2023dvk}.

In coordinate space, normalizing flows have been used for importance sampling in variational calculations of light nuclei~\cite{Wen:2025mlq}.
The Schr\"odinger Generator has been used to sample prescribed nuclear distributions and reproduce short-range two-nucleon correlations~\cite{Jiang:2026fvr}.
An open question is how well different generative models can reproduce the one-body density and the two- and three-nucleon correlations of the reference configurations.

In this work, we employ VMC, an ab initio nuclear point-cloud dataset, to evaluate the physical fidelity of generative models. 
% We construct training datasets from VMC-based configurations of $^{16}$O that contain nontrivial two- and three-body correlations. 
We have developed a Monte Carlo sampling method that can simultaneously satisfy the one-nucleon, two-nucleon, and three-nucleon distributions extracted from VMC-based configurations of $^{16}$O.
We then train representative generative models, including normalizing flows, diffusion models, and flow-matching models, and compare their generated samples with the reference data using nuclear-structure observables. In particular, we analyze the single-nucleon density together with two- and three-nucleon distributions, rather than relying only on global or one-body observables.
Our results show that the training data generated by the Monte Carlo sampler faithfully preserve the one-body density and multi-nucleon correlation structures of the original VMC $^{16}$O configurations. The Transformer flow matching model is substantially faster than the conventional side-C3 sampler. Among the models studied here, only the Transformer-based flow matching model consistently captures the physical correlations present in the ab initio data.

% Our results show that the training data generated by the Monte Carlo sampler faithfully preserve the one-body density and multi-nucleon correlation structures of the original VMC $^{16}$O configurations. The trained Transformer FM model further achieves an approximately 251-fold speedup over the conventional side-C3 sampler. Among the models studied here, only the Transformer-based FM model consistently captures the physical correlations present in the ab initio data. Models that reproduce the one-body density but fail to learn internal nucleon correlations do not provide faithful nuclear configurations. This demonstrates that generative models can learn point-cloud distributions with genuine physical content, provided that their architecture is sufficiently expressive to represent correlated many-body structure.

\sect{Methods}

\subsection{Flow Matching Model}

\begin{figure*}[t]
\centering
\includegraphics[width=\textwidth]{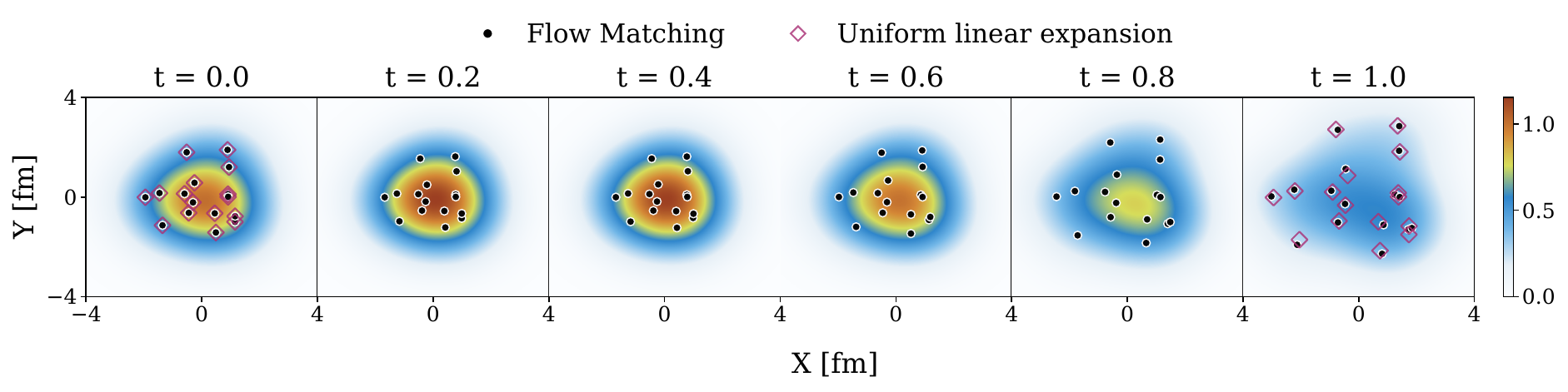}

\caption{\(x\)-\(y\) projection of the flow matching ODE sampling process. Sixteen nucleons are initialized from a random distribution at \(t=0\) and continuously transported toward the target distribution under the learned velocity field. Black points: learned flow matching transport; pink diamonds: uniform linear expansion.The uniform expansion factor is the ratio of the upper-right nucleon’s final to initial distance from the center of mass in the \(x\)–\(y\) projection (\(s_f \approx 1.436\)).}
\label{fig:flow_process}
\end{figure*}

\begin{figure}[t]
    \centering
    \includegraphics[width=\linewidth]{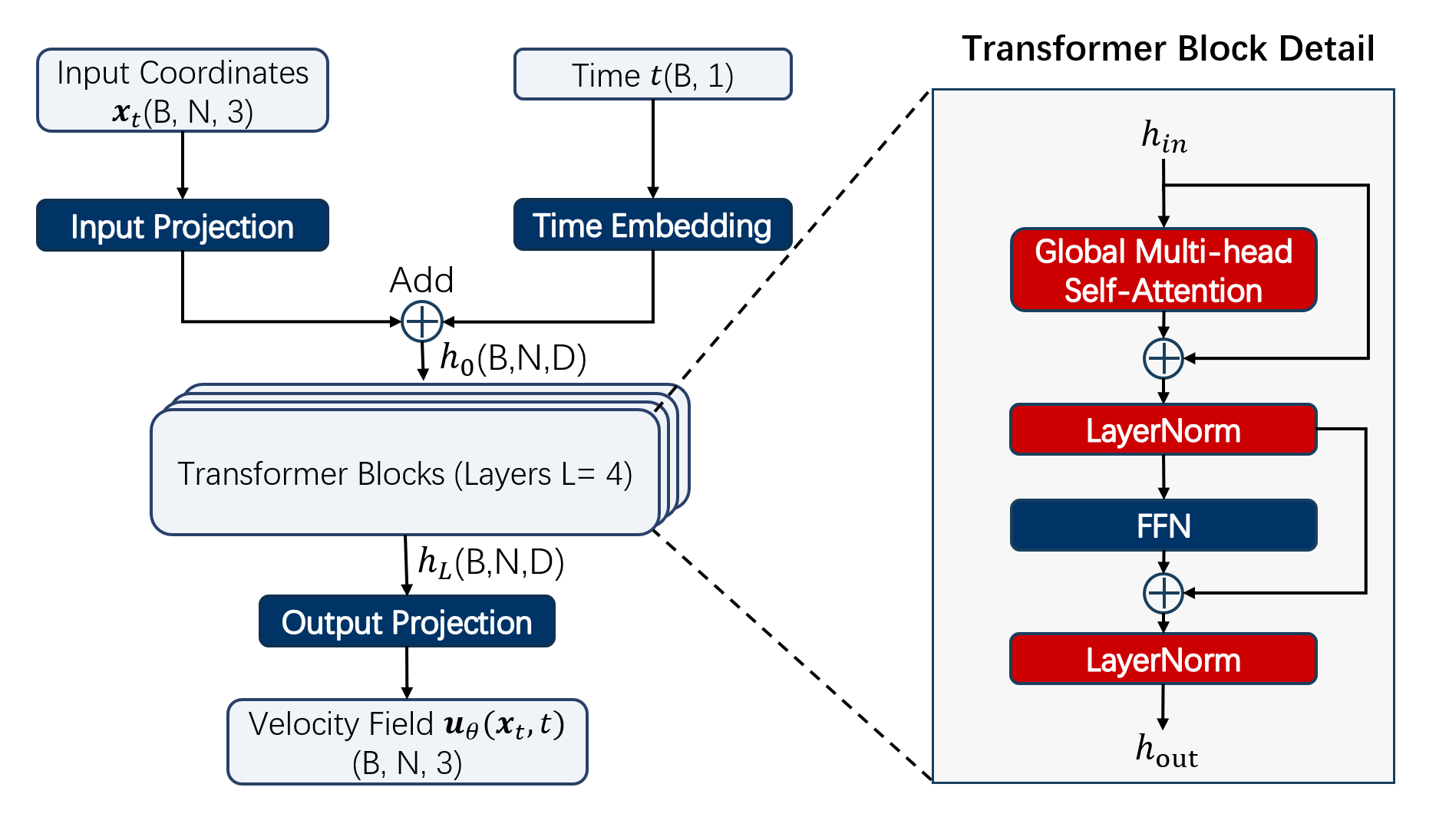}
    \caption{architecture of the Transformer Flow Matching model.}
    \label{fig:tfm_structure}
\end{figure}

To describe the spatial distributions of nucleon configurations, we
evaluated several generative modeling approaches, including normalizing
flows, diffusion models, and flow matching. Here we introduce the
flow matching approach; the other methods are described in the Appendix.

Flow matching is a generative modeling method that learns a continuous transformation between probability distributions~\cite{Lipman:2023hef}. 
%Instead of directly modeling a complex data distribution, 
Flow matching learns a velocity field that transports samples from a simple prior distribution to the target distribution. The transformation is described by an ordinary differential equation (ODE), with the velocity field parameterized by a neural network:
\begin{equation}
\frac{d\mathbf{x}_t}{dt} = \mathbf{u}_\theta(\mathbf{x}_t,t)
\label{eq:ode}
\end{equation}

% In this work, each sample represents a configuration of 16 nucleons, with their Cartesian coordinates arranged in a $ (16\times3) $ array. The goal is to construct a time-dependent probability path $p_t(\mathbf{x})$, with $t\in[0,1]$, such that
Let $p_0$ denote a standard Gaussian distribution and $p_1=p_{\mathrm{data}}$ the target data distribution. We aim to construct a time-dependent probability path $p_t(\mathbf{x})$, with $t\in[0,1]$, connecting these two distributions. We independently sample $\mathbf{x}_0\sim p_0$ and $\mathbf{x}_1\sim p_1$, and define a linear interpolation between them:
\begin{equation}
  \mathbf{x}_t=(1-t)\mathbf{x}_0+t\mathbf{x}_1
  \label{eq:interpolation}
\end{equation}

Since both endpoints are randomly sampled, \(\mathbf{x}_t\) is also a random variable with a time-dependent probability distribution. For a given target sample \(\mathbf{x}_1\), its conditional distribution is Gaussian,
\begin{equation}
    p_t(\mathbf{x}\mid\mathbf{x}_1)
    =
    \mathcal N\left(
    \mathbf{x};t\mathbf{x}_1,(1-t)^2I
    \right)
\end{equation}

The marginal probability density is then obtained by averaging over all target samples,
\begin{equation}
    p_t(\mathbf{x})=
    \int p_t(\mathbf{x}\mid\mathbf{x}_1)
    p_1(\mathbf{x}_1)\,d\mathbf{x}_1
\end{equation}

This construction defines a continuous probability path connecting the Gaussian prior to the target data distribution.
To describe how this distribution evolves, we introduce a time-dependent velocity field \(\mathbf{u}_t(\mathbf{x})\).
Differentiating Eq.~\eqref{eq:interpolation} with respect to time gives the velocity of each interpolated sample,
\begin{equation}
    \frac{d\mathbf{x}_t}{dt}
    =\mathbf{x}_1-\mathbf{x}_0=\mathbf u_t(\mathbf x\mid\mathbf x_1)
\end{equation}

The marginal velocity field is obtained by averaging
the conditional velocities over all target samples,
weighted by their conditional probabilities at
the intermediate position 
\begin{equation}
    \mathbf u_t(\mathbf x)
=
\int
\mathbf u_t(\mathbf x\mid\mathbf x_1)
p(\mathbf x_1\mid\mathbf x_t=\mathbf x)
d\mathbf x_1
\end{equation}

where
\begin{equation}
p(\mathbf x_1\mid\mathbf x_t=\mathbf x)
=
\frac{
p_t(\mathbf x\mid\mathbf x_1)
p(\mathbf x_1)
}{
p_t(\mathbf x)
}
\end{equation}

Equivalently, this can be expressed as a conditional
expectation,
\begin{equation}
    \mathbf{u}_t(\mathbf{x})
    =
    \mathbb{E}\left[
        \mathbf{x}_1-\mathbf{x}_0
        \mid \mathbf{x}_t=\mathbf{x}
    \right].
    \label{eq:marginal_velocity}
\end{equation}

This means: at time $t$, find the average velocity over all possible sample pairs whose intermediate position is $\mathbf{x}$.
Below, we prove that the marginal velocity field $\mathbf{u}_t$ indeed generates the probability path $p_t$ constructed above. 

The evolution of the probability density must satisfy the continuity equation,
\begin{equation}
    \frac{\partial p_t(\mathbf{x})}{\partial t}
    +
    \nabla_{\mathbf{x}}\cdot
    \left[p_t(\mathbf{x})\mathbf{u}_t(\mathbf{x})\right]=0
    \label{eq.continuity equation}
\end{equation}

%The velocity field can be related directly to the random interpolation. Differentiating Eq.~\eqref{eq:interpolation} with respect to time gives the velocity of each interpolated sample,
% \begin{equation}
%     \frac{d\mathbf{x}_t}{dt}
%     =\mathbf{x}_1-\mathbf{x}_0
% \end{equation}

For any smooth test function \(\varphi(\mathbf{x})\), the time evolution of its expectation can be written as
\begin{equation}
    \begin{aligned}
    \frac{d}{dt}\mathbb E[\varphi(\mathbf{x}_t)]
    &=
    \mathbb E\left[
    \nabla\varphi(\mathbf{x}_t)\cdot
    (\mathbf{x}_1-\mathbf{x}_0)
    \right]\\
    &=
    \int p_t(\mathbf{x})\nabla\varphi(\mathbf{x})
    \cdot\mathbf{u}_t(\mathbf{x})\,d\mathbf{x},
    \end{aligned}
    \label{eq:phi}
\end{equation}

where
\begin{equation}
    \mathbf{u}_t(\mathbf{x})=
    \mathbb E\left[
    \mathbf{x}_1-\mathbf{x}_0
    \mid\mathbf{x}_t=\mathbf{x}
    \right]
    \label{u_t_x}
\end{equation}

Using the definition of the expectation and applying integration by parts to Eq.~\eqref{eq:phi}, we obtain
\begin{equation}
\begin{aligned}
\int \varphi(\mathbf{x})
\frac{\partial p_t(\mathbf{x})}{\partial t}
\,d\mathbf{x}
&=
\int p_t(\mathbf{x})
\mathbf{u}_t(\mathbf{x})
\cdot\nabla_{\mathbf{x}}\varphi(\mathbf{x})
\,d\mathbf{x}\\
&=
-\int \varphi(\mathbf{x})
\nabla_{\mathbf{x}}\cdot
\left[p_t(\mathbf{x})\mathbf{u}_t(\mathbf{x})\right]
\,d\mathbf{x}.
\label{int_continuity equation}
\end{aligned}
\end{equation}

Since Eq.~\eqref{int_continuity equation} holds for every \(\varphi(\mathbf{x})\), it yields the continuity equation in Eq.~\eqref{eq.continuity equation}. Thus, the velocity field defined in Eq.~\eqref{u_t_x} governs the evolution of the marginal probability distribution \(p_t\).

The network is optimized using a mean-squared error loss of the form:
\begin{equation}
\mathcal{L}(\theta)
=
\mathbb{E}_{\substack{
t\sim\mathcal{U}(0,1)\\
\mathbf{x}_0\sim p_0,\;\mathbf{x}_1\sim p_1
}}
\left[
\left\|
\mathbf{u}_{\theta}(\mathbf{x}_t,t)
-
(\mathbf{x}_1-\mathbf{x}_0)
\right\|_2^2
\right].
\label{eq:fm_loss}
\end{equation}

Once trained, the neural network defines a continuous normalizing flow through the ordinary differential equation\eqref{eq:ode}.Starting from \(\mathbf{x}_0\sim p_0\), numerical integration from \(t=0\) to \(t=1\) produces a new configuration approximating the target distribution.  In this work, we use the explicit midpoint method to solve the ODE. On our $^{16}$O data, the flow matching ODE sampling process is illustrated in Fig. \ref{fig:flow_process}.
% Flow matching provides a framework for training continuous normalizing
% flows through regression of a time-dependent vector
% field~\cite{Lipman:2023hef}. From a probabilistic perspective,
% it introduces a continuous path of distributions $p_t(\mathbf{x})$
% connecting a simple prior $p_0(\mathbf{x})$ to the target distribution
% $p_1(\mathbf{x})$. The evolution of this probability density satisfies
% the continuity equation,

\textbf{Attention mechanism:}
To capture the long-range correlations and many-body interactions between the $N=16$ nucleons, we utilize a global multi-head attention mechanism.

Self-attention aggregates information across input elements using learned, input-dependent weights~\cite{Vaswani:2017lxt}. For $n$ input elements with feature dimension $D$, let $H\in\mathbb{R}^{n\times D}$. Each head computes query, key, and value matrices through learned projections,
\begin{equation}
Q=HW^Q,\qquad K=HW^K,\qquad V=HW^V.
\end{equation}
Here, head indices are omitted, and each head has its own projection matrices. The values are combined as
\begin{equation}
\mathrm{Attention}(Q,K,V)
=\mathrm{softmax}\!\left(\frac{QK^\top}{\sqrt{d_k}}\right)V,
\end{equation}
where $d_k$ is the query/key dimension and softmax acts row-wise. Each output is thus a weighted sum of all value vectors, with weights determined by query--key similarity. The factor $1/\sqrt{d_k}$ controls the scale of the dot products. Global attention enables direct information exchange among all input elements; multiple heads use separate projections, and their outputs are concatenated and linearly projected to dimension $D$.

We incorporate this mechanism into the flow matching velocity network shown in Fig.~\ref{fig:tfm_structure}, with $n=N=16$ nucleons per configuration. The coordinates $\mathbf{x}_t\in\mathbb{R}^{B\times N\times3}$, with batch size $B$, are linearly projected to $D$-dimensional features. A time embedding $t_{\mathrm{emb}}=\mathrm{MLP}([\sin(\omega t),\cos(\omega t)])$, where $\omega$ is a frequency vector, has the same dimension and is added to every nucleon's features within each configuration. The resulting $h_0\in\mathbb{R}^{B\times N\times D}$ passes through stacked Transformer blocks ($L=4$ in the figure). Each block contains global multi-head self-attention followed by a pointwise feed-forward network, each with residual addition followed by layer normalization. Attention exchanges information among nucleons, while the feed-forward network transforms their features independently. A final linear projection produces $\mathbf{u}_{\theta}(\mathbf{x}_t,t)\in\mathbb{R}^{B\times N\times3}$, allowing each nucleon's velocity to depend on the full configuration and thereby represent many-body spatial correlations. We also vary the number of blocks to assess its effect on nucleon generation.

\textbf{Training:}
For the flow-matching experiments, we used separate Monte Carlo datasets incorporating two- and three-nucleon correlations, each containing 100,000 configurations of \(^{16}\mathrm{O}\). Each configuration constituted one event and was represented by a \(16 \times 3\) array containing the Cartesian coordinates of the 16 nucleons. The coordinates were expressed in units of 10 fm for training. All configurations in each dataset were used for training and shuffled at the beginning of each epoch; no separate validation or test set was reserved.

We trained each generative model in PyTorch on a single NVIDIA GeForce RTX 5090 GPU
for 5,000 epochs with a batch size of 128 configurations, yielding
781 optimizer steps per epoch. This corresponded to 781 parameter updates per epoch. We used the AdamW optimizer with an initial learning rate of \(5 \times 10^{-4}\) and a weight decay of \(10^{-4}\). The learning rate was reduced to \(10^{-6}\) over the training run using a cosine annealing schedule. The velocity field was optimized using the mean squared error between the predicted and target velocities. For each training batch, the interpolation time was sampled uniformly from \([0,1]\), and the initial coordinates were drawn from an isotropic Gaussian distribution with a standard deviation of 0.1 in the scaled coordinates. The random seed was set to 42, and the model weights from the final epoch were used for evaluation.The flow matching model with 4 transformer layers has 563,843 trainable parameters.

For evaluation, we generated 100,000 configurations from each trained model. For the flow matching models, the learned velocity field was integrated from (t=0) to (t=1) using the explicit midpoint method with 1,000 uniform time steps, starting from the same Gaussian distribution used during training. The generated coordinates were then converted back to femtometres. We assessed the generated distributions by comparing the single-nucleon radial density, two-nucleon separation distribution, and three-nucleon side–midpoint distributions with the corresponding training data and a variational Monte Carlo (VMC) reference ensemble containing 6,000 configurations. The calculation methods for the single-nucleon radial density, two-nucleon separation distribution, and three-nucleon side–midpoint distributions are described in the Appendix.

\subsection{Data Sampling}
\subsubsection{2nc data representation}

% \begin{table*}[!htb]
% \begin{center}
% \caption{Coefficients of polynomial function $C(\Delta r)=\sum_{i=0}^{n}a_i \Delta r^i$.}
% \begin{tabular}{|c|c|c|c|c|}
%     \hline
%     $a_0$-$a_3$   &1.00547756316    &-0.09118891837        &2.28906649136     &-34.11966099655\\
%     \hline
%     $a_4$-$a_7$    &204.85019736951    &-735.87975376369        &1619.73061995975     &-2325.40229004033\\
%     \hline
%     $a_8$-$a_{11}$   &2292.23465815435    &-1596.85102844322        &789.97353268919     &-269.16568289196\\
%     \hline
%     $a_{12}$-$a_{15}$   &55.53686919901    &-2.26452740059        &-2.69447194442     &1.00172060913\\
%     \hline
%     $a_{16}$-$a_{19}$  &-0.19068811248    &0.02181921704        &-0.00142837921     &0.00004143056\\
%     \hline
% \end{tabular}
% \label{table:coefficients}
% \end{center}
% \end{table*}
\begin{figure}[htbp]
    \centering
    \includegraphics[width=\linewidth]{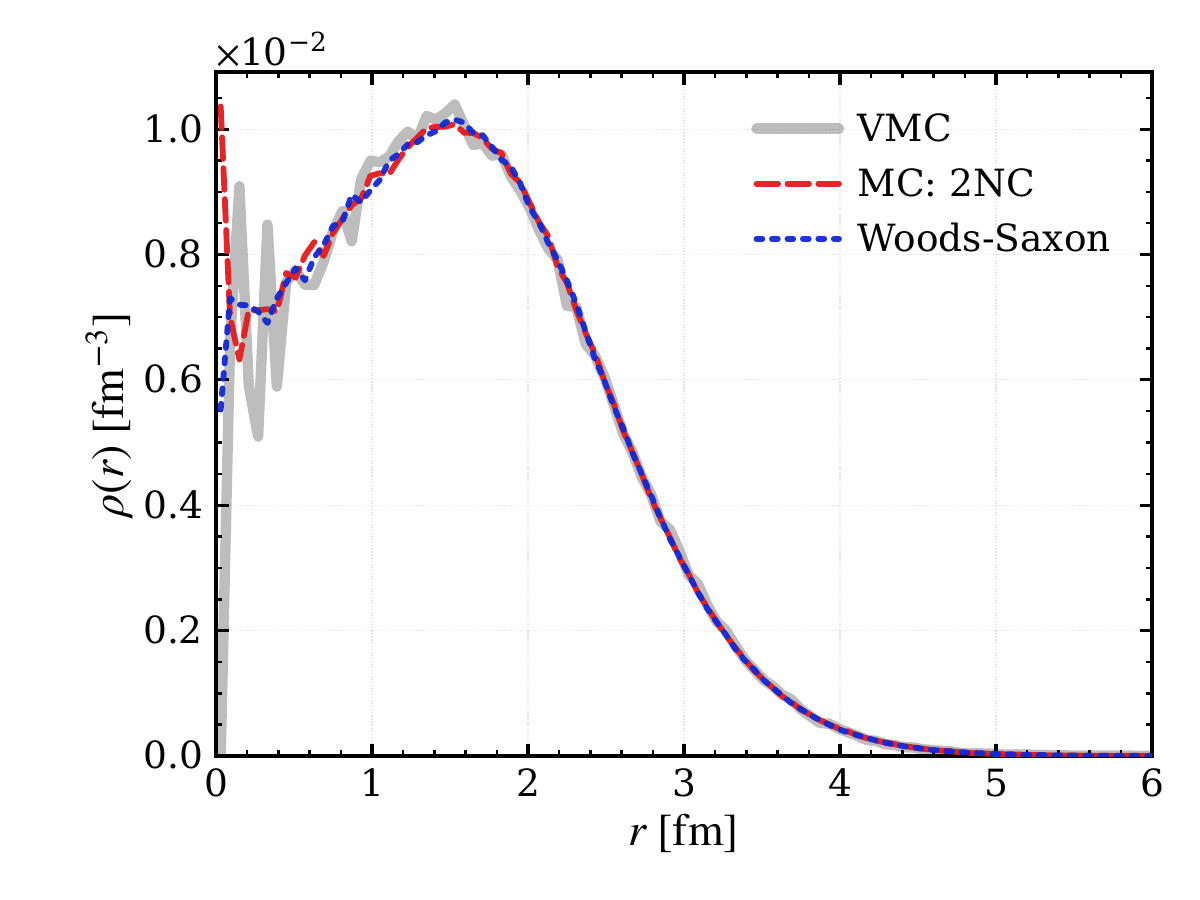}
    \par\vspace{-3mm}
    \includegraphics[width=\linewidth]{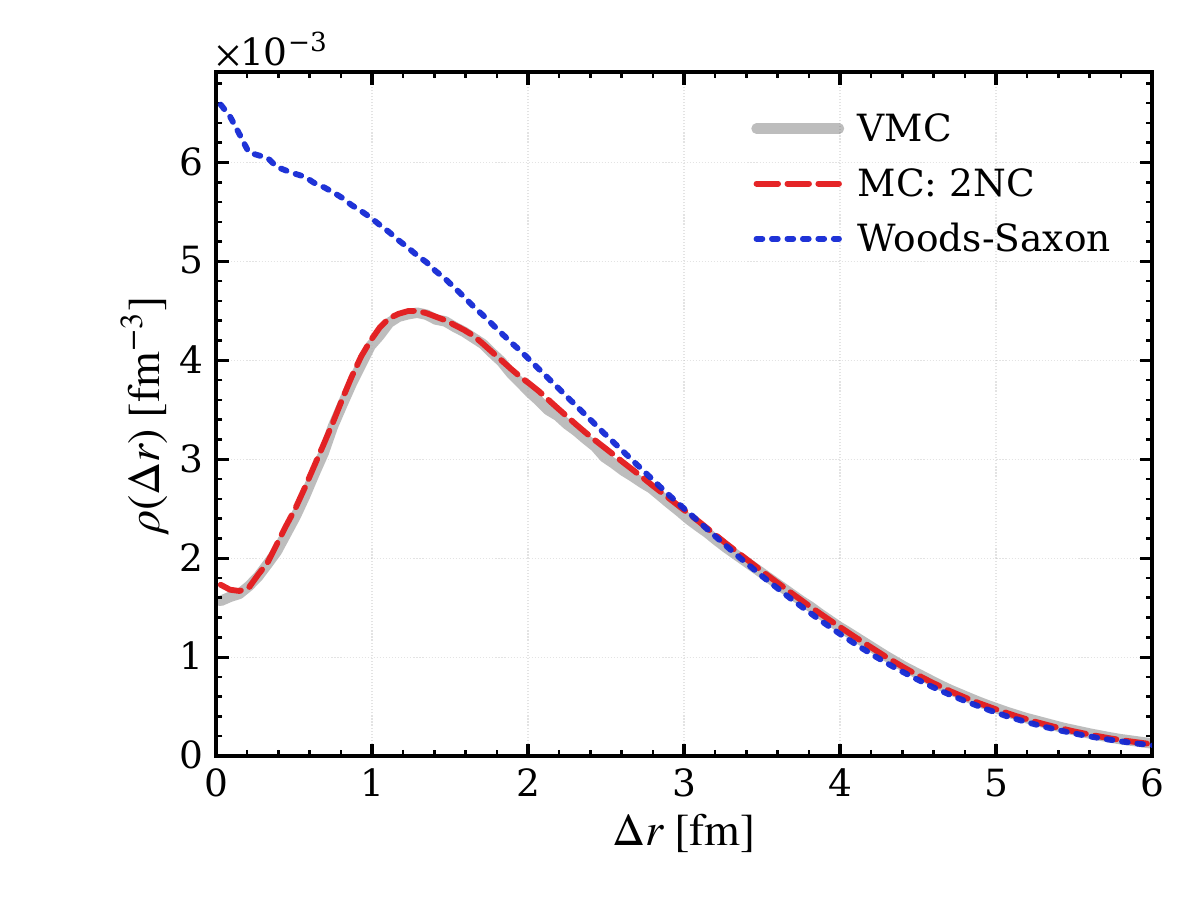}
    \caption{Comparison of Monte Carlo sampling results with VMC and Woods–Saxon distributions for $^{16}$O. The upper and lower panels show the single-nucleon radial density $\rho(r)$ and the two-nucleon relative-distance distribution $\rho(\Delta r)$, respectively. The gray solid curves represent the VMC reference distributions, while the red dashed and blue dotted curves correspond to Monte Carlo sampling with two-nucleon correlations (MC: 2NC) and Woods–Saxon sampling, respectively.
}
    \label{fig:delta_r_sampling}

\end{figure}

\begin{figure*}[t]
\centering
\includegraphics[width=0.65\textwidth]{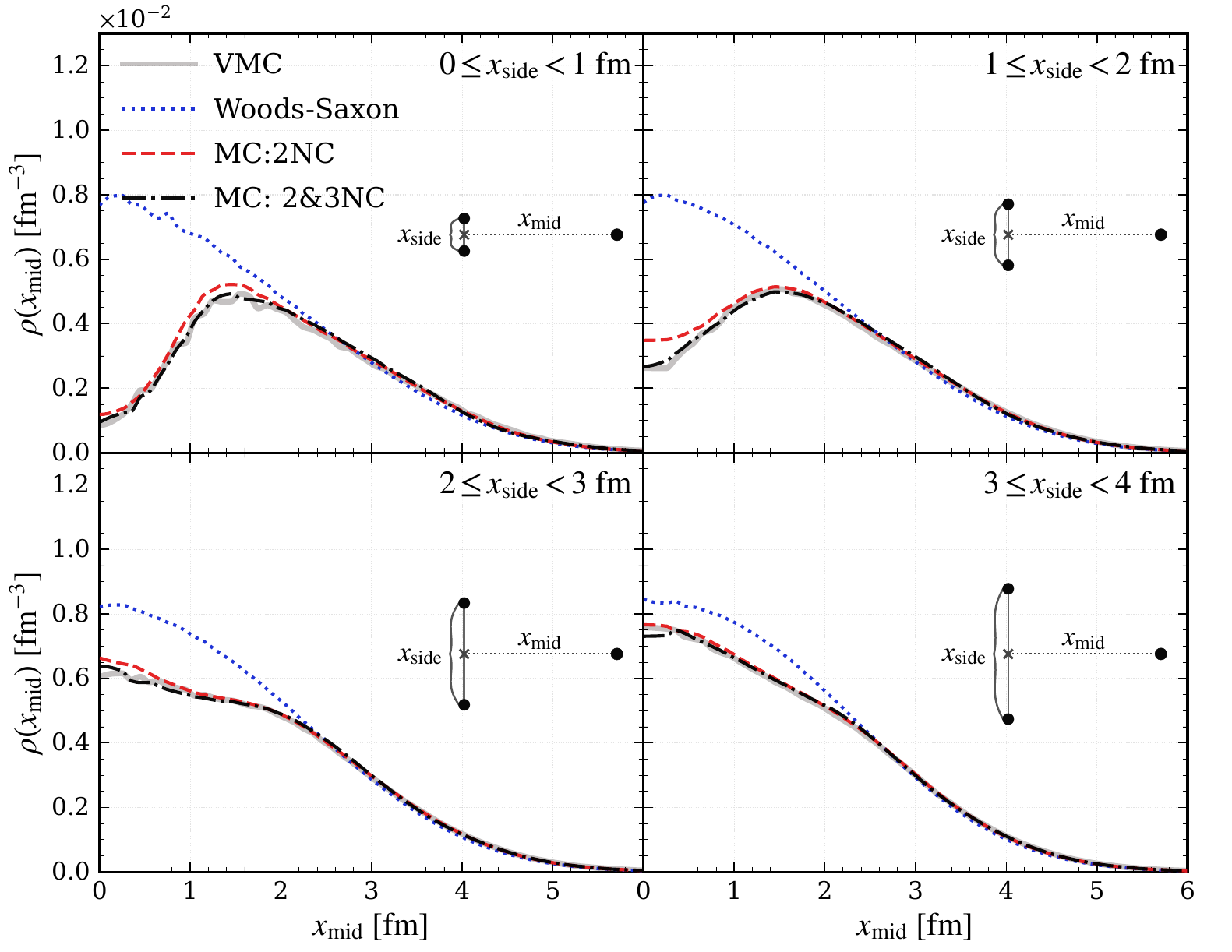}

\caption{Comparison of three-nucleon midpoint densities obtained 
from VMC, Woods--Saxon sampling, and Monte Carlo sampling with 
two- and three-nucleon correlations.
The conditional three-nucleon midpoint density
$\rho(x_{\mathrm{mid}}\mid x_{\mathrm{side}}\in I)$
is evaluated for different intervals $I$ of the reference-pair 
separation.
For each nucleon triplet $(i,j,k)$,
$x_{\mathrm{side}}=|\mathbf{r}_i-\mathbf{r}_j|$
denotes the separation of the reference pair $(i,j)$, and
$x_{\mathrm{mid}}
=\left|\mathbf{r}_k-(\mathbf{r}_i+\mathbf{r}_j)/2\right|$
is the distance of the remaining nucleon $k$ from the pair midpoint.
The four panels correspond to different intervals of the 
reference-pair separation $x_{\mathrm{side}}$, with the insets 
illustrating the corresponding geometrical configurations.}
\label{fig:c3_correlation}
\end{figure*}

The 6,000 reference VMC configurations for $^{16}$O were obtained from the dataset distributed with TGlauberMC v2.7~\cite{Loizides:2014vua} and described in Ref.~\cite{Lim:2018huo}. Based on these configurations, we generated the {\it nn-corr} dataset using the Monte Carlo sampling method incorporating two-nucleon correlations from \cite{Huang:2025uvc}, which was then used to train the generative models.

%For the spherical $^{16}$O nucleus, the single-nucleon density was parametrized using a generalized four-parameter Woods--Saxon form\cite{Sun:2025qll,Heisenberg:1969nlc},

For the $^{16}$O one-body point-nucleon density, we adopt the
four-parameter Fermi form used for the $^{208}$Pb charge
density~\cite{Heisenberg:1969nlc,Sun:2025qll},
\begin{align}
    \rho(r)=\rho_0
    \frac{1+w(r/R)^2}
    {1+\exp\!\left[(r^n-R^n)/a^n\right]},
    \label{eq:woodsaxon}
\end{align}
where $R$ and $a$ are radial scale parameters, and $w$ and $n$ control the density profile. The normalization constant $\rho_0$ satisfies $4\pi\int_0^\infty r^2\rho(r)\,dr=A$, with $A=16$. The parameter values were $R=1.33780$~fm, $a=1.34650$~fm, $w=1.06306$, and $n=1.71252$. 
%The probability density functions for the radial coordinate $r$, the polar angle $\theta$ and the azimuthal angle $\phi$ are given by
% \begin{equation}
% \begin{aligned}
%     p(r) &= {4\pi r^2 \rho(r) / A} \ ,\ r \in [0, \infty], \\
%     p(\theta) &= {\sin\theta \over 2}\ ,\ \theta \in [0, \pi], \\
%     p(\phi) &= {1 \over 2\pi}\ , \ \phi \in [0, 2\pi].
% \end{aligned}
% \end{equation}

The probability two-nucleon density distribution of can be approximated by,
\begin{align}
    \rho(\mathbf{r_1},\mathbf{r_2})=\rho(\Delta r) \approx \rho(r_1)\rho(r_2)[1-C_2(\Delta r)]
    \label{c_deltar_rho}
\end{align}
\begin{align}
    C_2(\Delta r) = 1 - \rho_c(\Delta r)/\rho_u(\Delta r)
    \label{c_deltar}
\end{align}
where $\Delta r = |\mathbf{r_1}-\mathbf{r_2}|$, and $\rho_c(\Delta r)$ and $\rho_u(\Delta r)$ represent the relative distance distribution of nucleon pairs with and without consideration of two-nucleon distribution functions. 

% By polynomial fitting, we obtain an approximate expression for the correlation function $C(\Delta r)$ in the interval $\Delta r \in [0,4]$ fm:
% \begin{align}
%     C(\Delta r)=\sum_{i=0}^{n}a_i \Delta r^i,
% \end{align}
% where $a_i$ represents the coefficient of the i-th order whose values are given in Table.~\ref{table:coefficients}. Using formula \ref{c_deltar}, we can calculate the second term on the right-hand side:
% \begin{equation}
%     P_{accept}(\Delta r)= 1 - C(\Delta r),
%     \label{P_deltar}
% \end{equation}
% which is the acceptance probability of nucleons with relative distances in the interval $\Delta r\in [0,4]$ fm. 
First, we sample the radial coordinates of 16 nucleons in a $^{16}$O nucleus from the radial probability density corresponding to Eq.~\eqref{eq:woodsaxon}. Then, for each nucleon, we generate its spatial coordinates $(x, y, z)$ in sequence, while calculating the relative distances between the newly sampled nucleon and all previously accepted nucleons. The probability of accepting the new nucleon is given by $\min\{1,\prod_i [1-C_2(\Delta r_i)]\}$, where $\Delta r_i$ is the relative distance between the coordinates of the newly proposed nucleon and the $i$-th previously accepted nucleon. The resulting distribution of relative distances between the new nucleon and the existing ones should match the VMC calculations shown in Fig.~\ref{fig:delta_r_sampling}. If the proposed position is rejected, we will draw a new direction at the same radius until acceptance.

% For each $^{16}$O configuration, we independently sample 16 radii from the radial probability density $p(r)\propto 4\pi r^2\rho(r)$, with $\rho(r)$ given by Eq.~\eqref{eq:woodsaxon}. We place the nucleons in order of increasing radius and place the first nucleon uniformly on the sphere of its sampled radius. For each subsequent nucleon $k$, we propose an isotropic direction at its fixed radius and calculate its distance $\Delta r_{ki}=|\mathbf{r}_k-\mathbf{r}_i|$ from each previously placed nucleon $i$. We accept the proposed direction with probability
% \[
% P_{\rm acc}=\min\!\left\{1,\prod_{i<k}
% \bigl[1-C_2(\Delta r_{ki})\bigr]\right\},
% \]
% where each factor $1-C_2(\Delta r_{ki})$ in the product denotes the positive pair weight after calibration to the VMC pair-separation distribution. After rejection, we draw a new direction at the same radius. Figure~\ref{fig:delta_r_sampling} compares the separation distribution of all nucleon pairs per completed configuration with the VMC reference.

\subsubsection{Nucleon configuration sampling with three-body correlations}
Nucleon configuration with three-body correlations were also  used as training data. We employ an iterative, Metropolis-like rejection sampling method to generate initial-state nucleon configurations for an $^{16}$O system. The framework accounts for both two-nucleon (2NC) and projected three-nucleon (3NC) correlations on top of the baseline single-particle distribution.

For each event, the radial coordinates of $A=16$ nucleons are independently sampled from a standard Woods-Saxon distribution sequentially.
When $k-1$ nucleons have been successfully placed, a candidate coordinate $\mathbf{r}_k$ for the $k$-th nucleon is evaluated. The configuration's acceptance probability is governed by the accumulated 2NC and 3NC log-weights:
\begin{align}
    \ln W = \ln W_2 + \ln W_3
\end{align}
where the 2NC contribution is summed over pairs formed by the candidate and the previously placed nucleons,
\[
    \ln W_2 = \sum_{j=1}^{k-1} \ln\!\left[1-C_2(\Delta r_{kj})\right],
    \qquad \Delta r_{kj}=|\mathbf{r}_k-\mathbf{r}_j|.
\]
Here, $1-C_2$ denotes the calibrated positive pair factor used in the 2NC sampler.

The candidate coordinate is accepted according to a Metropolis-like rule:
\begin{align}
    P_{\text{accept}} = \min\left(1, \, \exp(\ln W)\right)
\end{align}
If a candidate is rejected, a new $\mathbf{r}_k$ is resampled from the baseline distribution. If no candidate is accepted within a maximum threshold of $10,000$ iterations, the final sampled coordinate is forced as a fallback to ensure completion.

To capture three-body structural effects, we introduce a side-midpoint coordinate system for any nucleon triplet $(\mathbf{r}_i, \mathbf{r}_j, \mathbf{r}_k)$. For a given pair separated by a distance $x_{\mathrm{side}} = |\mathbf{r}_i - \mathbf{r}_j|$, the distance from the third nucleon to the pair's midpoint is given by:
\begin{align}
    x_{\mathrm{mid}} = \left| \mathbf{r}_k - \frac{\mathbf{r}_i + \mathbf{r}_j}{2} \right|
\end{align}
For every triplet formed by the candidate $\mathbf{r}_k$ and two placed nucleons $(\mathbf{r}_i, \mathbf{r}_j)$, the 3NC weight incorporates three distinct oriented configurations:
\begin{align}
    \ln W_3 = \sum_{i < j < k} \sum_{\text{orient}} \lambda(x_{\mathrm{side}}, x_{\mathrm{mid}}) \cdot \ln C_3(x_{\mathrm{side}}, x_{\mathrm{mid}})
\end{align}
The baseline 3NC function $C_3(x_{\mathrm{side}}, x_{\mathrm{mid}})$ is pre-calculated across discrete $x_{\mathrm{side}}$-bins (ranging from $[0, 1)\text{ fm}$ to $[4, 5)\text{fm}$ as the ratio of midpoint densities between the target data and the 2NC-generated samples:
\begin{align}
    C_3(x_{\mathrm{side}}, x_{\mathrm{mid}}) = \frac{\rho_{\text{VMC}}(x_{\mathrm{side}}, x_{\mathrm{mid}})}{\rho_{\text{2NC}}(x_{\mathrm{side}}, x_{\mathrm{mid}})}
\end{align}
The parameter $\lambda(x_{\mathrm{side}}, x_{\mathrm{mid}})$ acts as a localized scaling index for the correlation strength.
The effect of the projected three-body correlation is depicted in Fig.~\ref{fig:c3_correlation}.

\sect{Results}
We first compare the sampling speeds of Transformer flow matching and side-C3. We then evaluate different generative models using single-nucleon distributions and two- and three-nucleon correlations, with VMC and our Monte Carlo results as benchmarks.

\subsection{Sampling speed comparison}

\begin{table}[t]
    \centering
    \caption{
    Sampling efficiency comparison between the conventional side-C3 sampler
    and the Transformer flow matching model for generating
    $^{16}\mathrm{O}$ configurations with three-body correlations.
    }
    \label{tab:sampling_speed}
    \begin{tabular}{lc}
        \hline
        Method &
        Sampling time(ms)  \\
        \hline
        side-C3 &
        $110.265 \pm 5.641$ \\

        Transformer FM &
        $3.470 \pm 0.005$  \\
        \hline
    \end{tabular}
\end{table}

For the three-body-correlated data, we compared the sampling efficiency of the trained Transformer flow matching model with that of the conventional side-C3 sampler for generating \(^{16}\mathrm{O}\) configurations. After warm-up, we timed five runs of 800 complete ${16}\mathrm{O}$ configurations per method. The side-C3 sampler used 16 single-threaded CPU processes on an Intel Core i7-14700K CPU, each generating 50 configurations per run. The Transformer flow matching used one NVIDIA GeForce RTX 4090 D GPU and generated all 800 configurations in a single batch with 1,000 explicit midpoint steps. As shown in Table~\ref{tab:sampling_speed}, the Transformer flow matching model reduced the average sampling time per configuration from 110.265 ms to 3.470 ms, corresponding to an approximately 32-fold speedup. Both methods were evaluated under identical computational conditions using an NVIDIA 4090D GPU, with model loading and data-saving times excluded.

\subsection{Reproduction of Nuclear Density Distributions and Correlations}

\begin{figure}[htp]
    \centering
    \includegraphics[width = 0.99\linewidth]{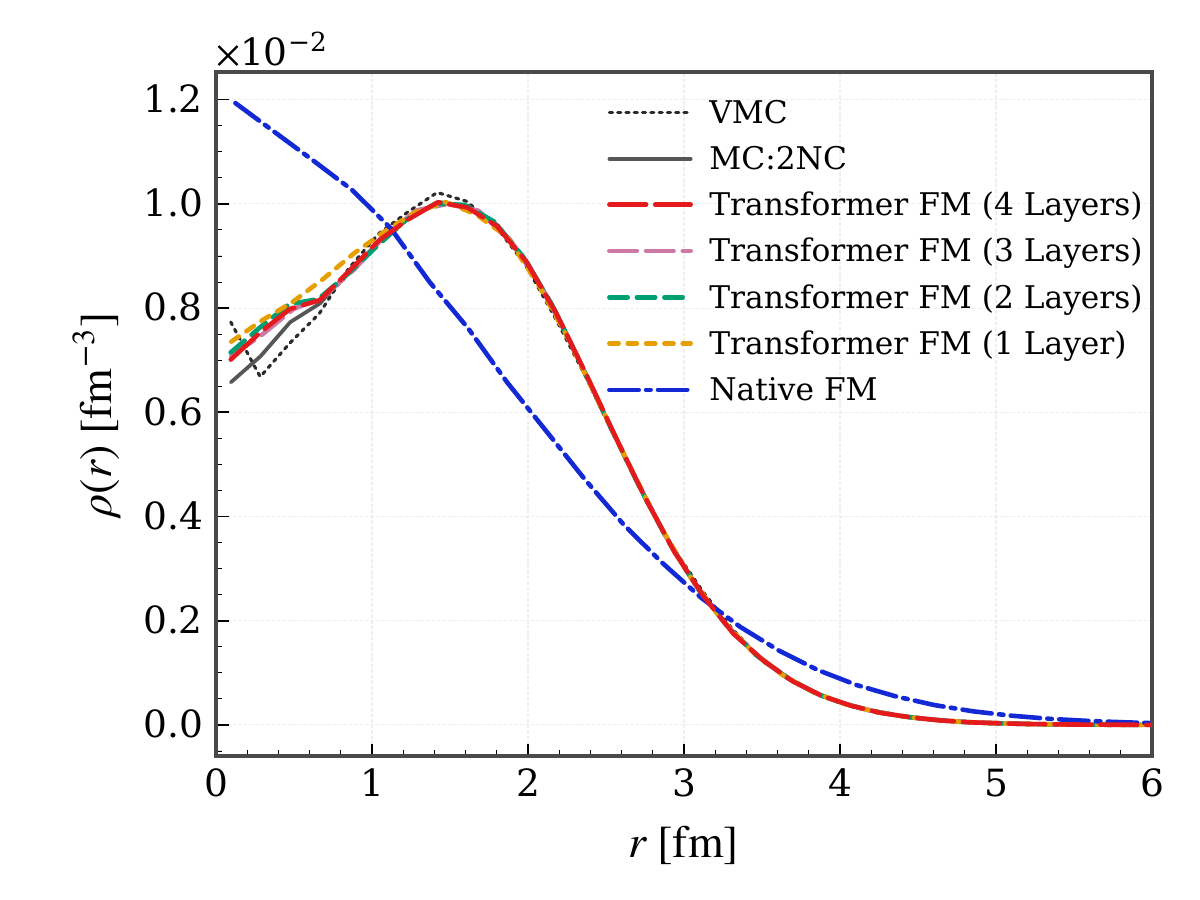}

    \includegraphics[width = 0.99\linewidth]{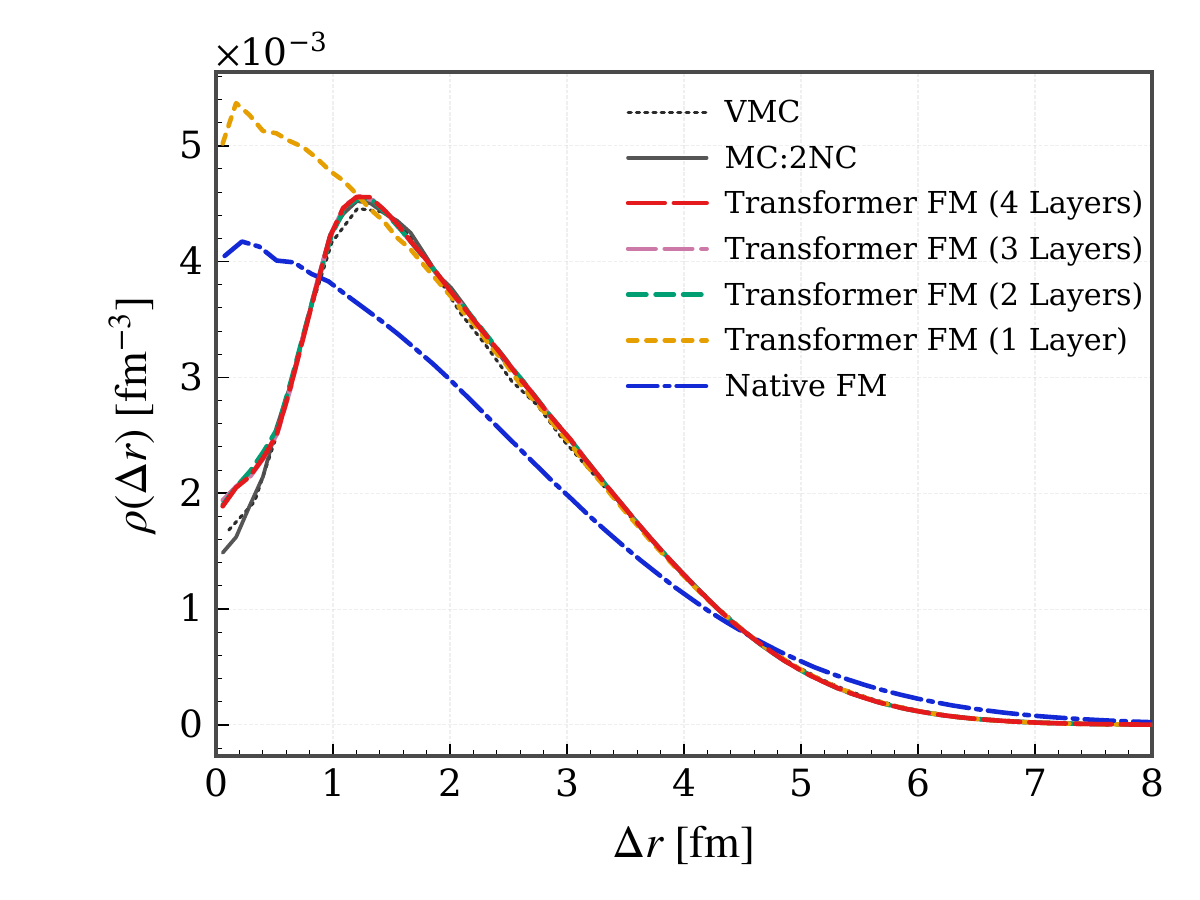}

    \caption{
    Effect of Transformer depth on the single-nucleon radial density $\rho(r)$ (upper panel) and the two-nucleon relative-distance density $\rho(\Delta r)$ (lower panel). Results from Transformer flow matching (Transformer FM) models with different numbers of layers and Native flow matching (native FM) are compared with those from our Monte Carlo sampler (MC:2NC) and VMC calculations.}

    \label{fig:compare_layers}
\end{figure}

Fig~\ref{fig:compare_layers} compares the single-nucleon radial density $\rho(r)$(upper panel) and two-nucleon relative distance distribution $\rho(\Delta r)$ (lower panel) from VMC, our Monte Carlo sampling method and flow matching generative model with and without transformer blocks. 
The dotted lines show $\rho(r)$ and $\rho(\Delta r)$ of nucleis from VMC ab-initio calculations. The solid lines are computed from configurations sampled using our Monte Carlo method with nucleon-pair correlation embedded. The four dashed lines show the results from Transformer flow matching with different number of transformer layers. The dot-dashed lines show results from a native flow matching without transformer.

The \(^{16}\mathrm{O}\) configurations generated by our Monte Carlo sampler successfully reproduce both \(\rho(r)\) and \(\rho(\Delta r)\) obtained from VMC calculations. Flow matching models with at least two Transformer layers also show good agreement with the VMC results for both distributions. In contrast, the model with only one Transformer layer reproduces \(\rho(r)\) but fails to accurately describe \(\rho(\Delta r)\) at short separations, indicating its limited ability to capture short-range correlations. Native flow matching, without Transformer blocks, exhibits even more pronounced deviations in both observables, failing to reproduce their characteristic peaks and overestimating the densities near the origin. Overall, the most significant differences among the models occur at short distances, while their predictions become increasingly similar at intermediate and larger distances. Nevertheless, discrepancies with the VMC reference remain at very small \(\Delta r\), even for the deeper Transformer models, possibly due to insufficient training statistics in this region.

The results indicate that Transformer layers are essential for capturing the nucleon distribution and pair correlations in strongly correlated point clouds. Without transformers, native flow matching fails at point-cloud generation, even in reproducing the single-nucleon distribution. One transformer block is sufficient to retain the single-nucleon distribution, whereas at least two transformer blocks are required to retain the nucleon-pair correlation.

\begin{figure}[htp]
    \centering

    \makebox[\linewidth][c]{%
        \hspace*{-0.04\linewidth}%
        \includegraphics[width=1.02\linewidth]{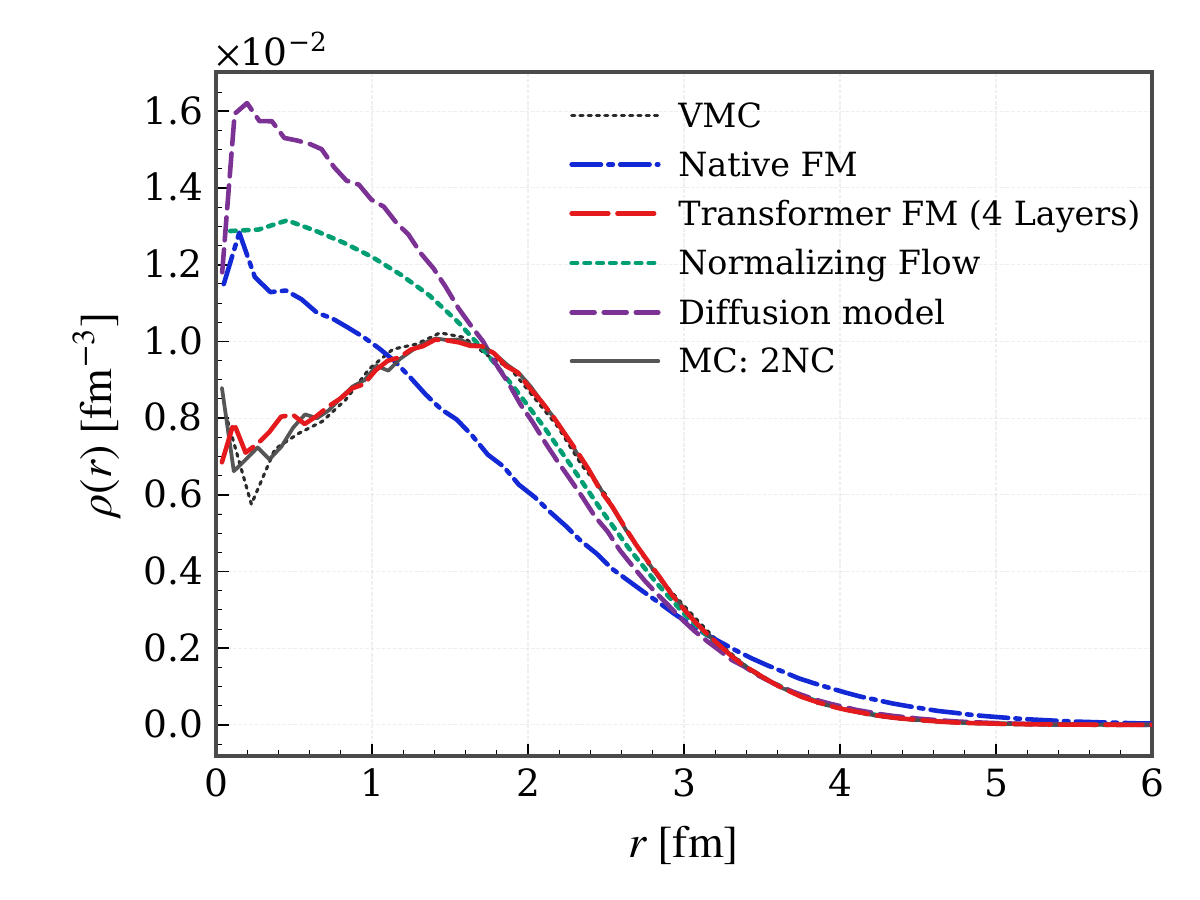}%
        \hspace*{0.04\linewidth}%
    }

    \par\vspace{-3mm}

    \makebox[\linewidth][c]{%
        \hspace*{-0.04\linewidth}%
        \includegraphics[width=1.02\linewidth]{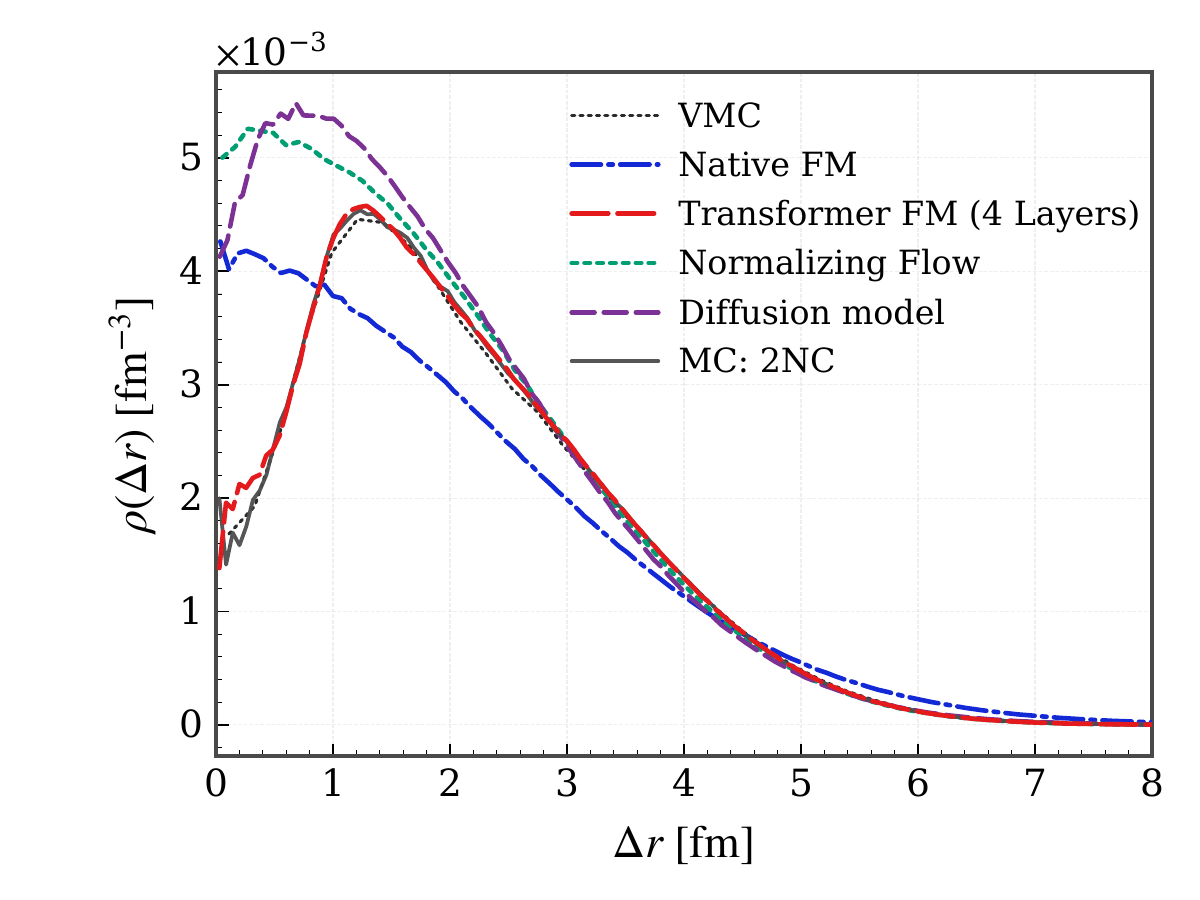}%
        \hspace*{0.04\linewidth}%
    }

    \caption{
    Comparison of the single-nucleon radial density $\rho(r)$ (upper panel) and the two-nucleon relative-distance density $\rho(\Delta r)$ (lower panel) obtained from VMC calculations, our Monte Carlo sampling method, and different generative models.
    }
    \label{fig:compare_models}
\end{figure}

Figure~\ref{fig:compare_models} compares the single-nucleon radial density $\rho(r)$(upper panel) and two-nucleon relative-distance distributions $\rho(\Delta r)$(lower panel) from VMC, our Monte Carlo sampling method and various models. 
The dotted lines show $\rho(r)$ and $\rho(\Delta r)$ of the nuclei from the VMC ab-initio calculations. The solid lines are computed from configurations sampled using our Monte Carlo method with nucleon-pair correlation embedded. The three dashed lines show the results from flow matching with four Transformer layers, diffusion model and Normalizing flow. The dot-dashed lines show results from a native flow matching without transformer.

The flow matching models with four Transformer layers reproduce both $\rho(r)$ and $\rho(\Delta r)$. However, Native flow matching, Diffusion model, and Normalizing flow, which do not incorporate Transformer blocks, exhibit significant deviations from the VMC results. Specifically, the Normalizing Flow and diffusion models describe the distributions reasonably well at intermediate and large distances but show clear deviations in the short-range region. 

These results suggest that the failure is not specific to native flow matching but is a common feature of popular generative models for point-cloud generation. Incorporating stacked transformer blocks improves the model's ability to capture the spatial distributions of nucleons, particularly the short-range correlations reflected in the two-nucleon relative-distance distribution.

\begin{figure*}[t]
\centering
\includegraphics[width=0.65\textwidth]{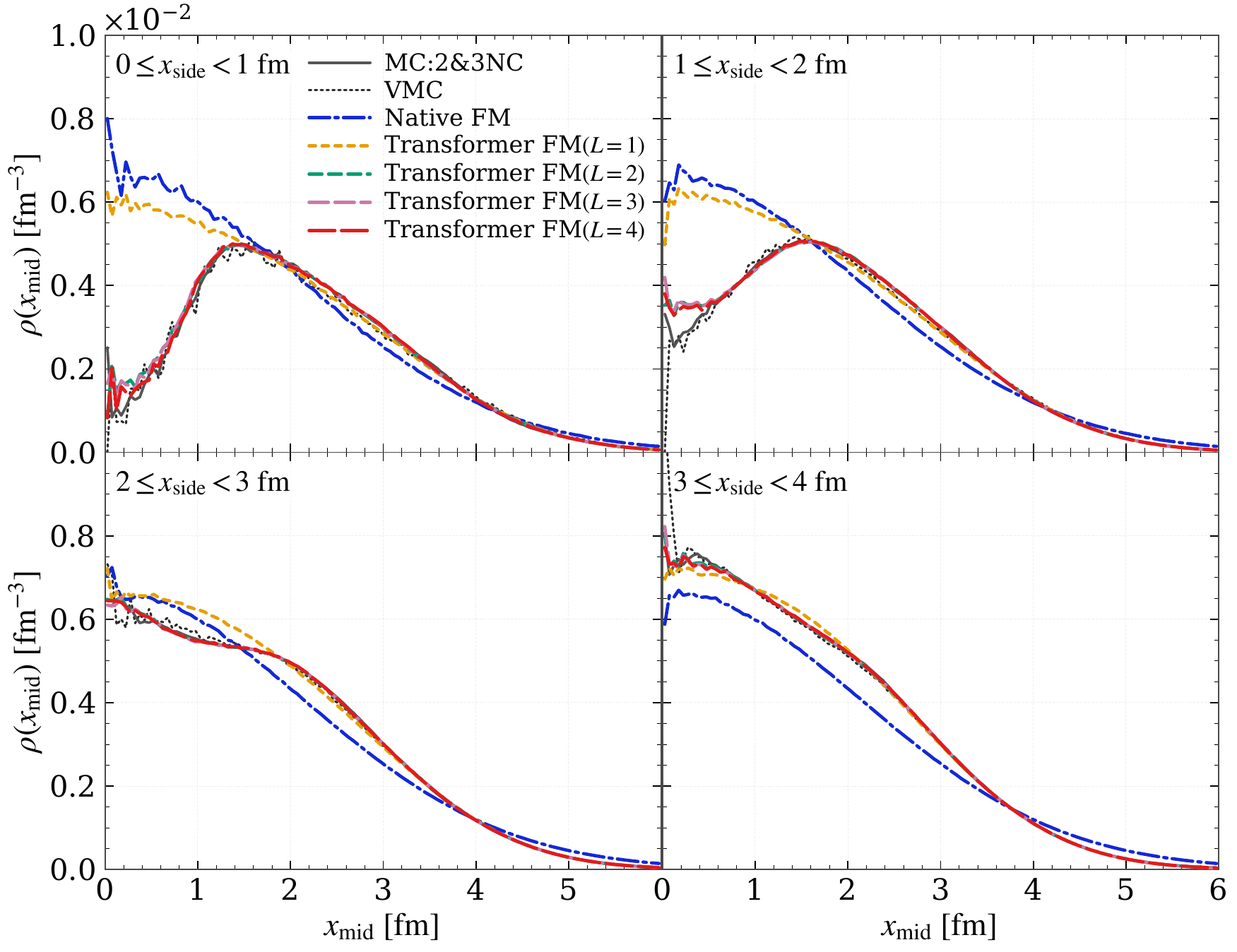}
\caption{Comparison of the conditional three-nucleon midpoint 
density $\rho(x_{\mathrm{mid}}\mid x_{\mathrm{side}}\in I)$
obtained from native flow matching (native FM) and Transformer flow matching (Transformer FM)
with different numbers of Transformer layers ($L=1,2,3,4$).
The VMC and Monte Carlo results with both two- and three-nucleon 
correlations (MC: 2\&3NC) are included for comparison. The four panels correspond to different intervals of the reference-pair
separation $x_{\mathrm{side}}$.}
\label{fig:c3_compare_models}
\end{figure*}

Fig.~\ref{fig:c3_compare_models} compares the conditional three-nucleon midpoint density, $\rho(x_{\mathrm{mid}}\mid x_{\mathrm{side}}\in I)$, obtained from Native flow matching and Transformer flow matching with $L=1,2,3,$ and $4$ layers. The four panels correspond to different intervals of the reference-pair separation, $x_{\mathrm{side}}$. 
 The dotted lines show $\rho(x_{\mathrm{mid}})$ of nucleis from VMC ab-initio calculations. The solid lines are computed from nucleis sampled using our Monte Carlo method with three-body correlation embedded. The four dashed lines show the results from Transformer flow matching with different number of transformer layers. The dot-dashed lines show results from a native flow matching without transformer.

\(^{16}\mathrm{O}\) configuration generated by our Monte Carlo sampler reproduces the conditional three-nucleon midpoint density obtained from from VMC method.
As the reference-pair separation $x_{\mathrm{side}}$ increases, the suppression of the density near $x_{\mathrm{mid}}=0$ gradually weakens, and the distribution evolves from a profile with a peak at finite $x_{\mathrm{mid}}$ toward a nearly monotonically decreasing profile.
The flow matching models with at least two transformer layers also reproduce $\rho(x_{\mathrm{mid}})$.  In contrast, the model with only one Transformer layer reproduces $\rho(x_{\mathrm{mid}}\mid 3<=x_{\mathrm{side}}<4 fm)$ but fails at other intervals, indicating its limited ability to capture short-range correlations. 
Native flow matching, without Transformer blocks, exhibits deviations at every interval.

%The results indicate that Transformer layer is very important to capture the three-body correlations between nucleons in the strongly correlated point cloud.

As shown previously, one transformer block is sufficient to retain the single-nucleon distribution but not the short-range correlation, whereas two transformer blocks retain both the single-nucleon distribution and the two-particle correlation. We therefore asked whether three transformer blocks would be needed to capture the three-nucleon correlation. However, Fig.~\ref{fig:c3_compare_models} shows that two transformer blocks are sufficient to capture the three-nucleon correlations. Thus, the number of transformer blocks does not grow linearly with the number of correlated nucleons.

\sect{Summary and discussion}%%%

The ability of modern generative models to faithfully reproduce strongly correlated point-cloud data remains insufficiently understood. A central challenge is how to quantitatively evaluate their performance using physically meaningful observables, moving beyond the visual inspection and qualitative image-based criteria commonly used to judge generative models. Nuclear systems provide a suitable test case because short-range correlations among nucleons generate nontrivial spatial structures that differ substantially from smooth mean-field distributions. 

In this work, we developed a Monte Carlo sampler to generate training configurations that reproduce the two- and three-body correlation structures extracted from VMC. This Monte Carlo sample can be in principle used in injecting two and three-nucleon correlations in heavy nucleus, for future heavy ion collision studies. We then use these correlated nucleon point clouds to evaluate several generative architectures, including normalizing flows, diffusion models, native flow matching, and Transformer flow matching. We demonstrate that they all fail in retaining the single-nucleon radial density distribution and the two-body correlation function. On the other hand, two transformer blocks are sufficient in retaining single-nucleon distribution, two-body and three-body correlations. 

Once trained, the Transformer flow matching model generates \(^{16}\mathrm{O}\) configurations approximately 32 times faster than the conventional side-C3 sampler. Among the generative models considered, the Transformer flow matching model yields the most accurate overall description. It reproduces not only the single-nucleon density distribution, but also the suppression of nucleon pairs at short relative distances and the dependence of the three-nucleon distribution on the reference-pair separation. In contrast, normalizing flows, diffusion models, and native flow matching are capable of partially capturing these features but fail to reproduce the overall spatial distributions and accurately describe short-range two- and three-body correlation structures.  These results indicate that explicitly modeling interactions among nucleons is essential for learning the underlying many-body distribution, and that the attention mechanism provides an effective means of capturing such correlations.

This interpretation is also consistent with the findings of Ref.~\cite{Araz:2024bom}. In that study, graph convolutions was used before the Transformer block in a collider event generator. However, we did ablation tests and obsverd that removing the local convolution module had little effect on the observables we examined. This suggests that the ability to learn short-range correlations arises primarily from the Transformer architecture itself, rather than from the auxiliary convolutional components.

Our results demonstrate that generative models can learn point-cloud distributions with genuine physical correlations. Once trained, the Transformer flow matching model can generate large numbers of correlated nuclear configurations much more efficiently than conventional sampling procedures, making it a promising surrogate sampler for collision simulations that require large initial-state datasets. Nevertheless, the present study is restricted to point clouds with a fixed number of nucleons. Future work could extend the present approach to systems with variable particle multiplicities using a two-stage generative framework: one network would sample the particle number, and a second would generate the full particle configuration conditioned on that number. This framework could be applied to final-state particle generation in high-energy nuclear collisions, with its accuracy assessed through multiplicity distributions, particle spectra, and multiparticle correlations. 

Our method establishes a practical template for learning correlation-preserving point-cloud distributions as fast Monte Carlo surrogates, a capability with broad relevance wherever expensive stochastic simulation of spatially correlated many-body systems remains a computational bottleneck.

%%
%==============================================================================================
%==================================  Acknowledgments  =========================================
%==============================================================================================

\begin{acknowledgments}
This work is supported in part by NSFC under Grant No. 12435009, No. 12075098, No. 92570117, the Outstanding Leading Talent Team Program of Central China Normal University (XJ2026000302) and CCNU26AI4S001, the Shenzhen Peacock fund under No. 2023TC0179, and Ministry of Science and Technology of China under Grant No. 2024YFA1611004. Computations in this work were carried out at the Nuclear Science Computing Center at Central China Normal University (NSC3).
\end{acknowledgments}

\bibliography{ref}% Produces the bibliography via BibTeX.

\clearpage
\appendix*
\section{}

\begin{figure}[htbp]
    \centering
    \includegraphics[width=0.48\textwidth]{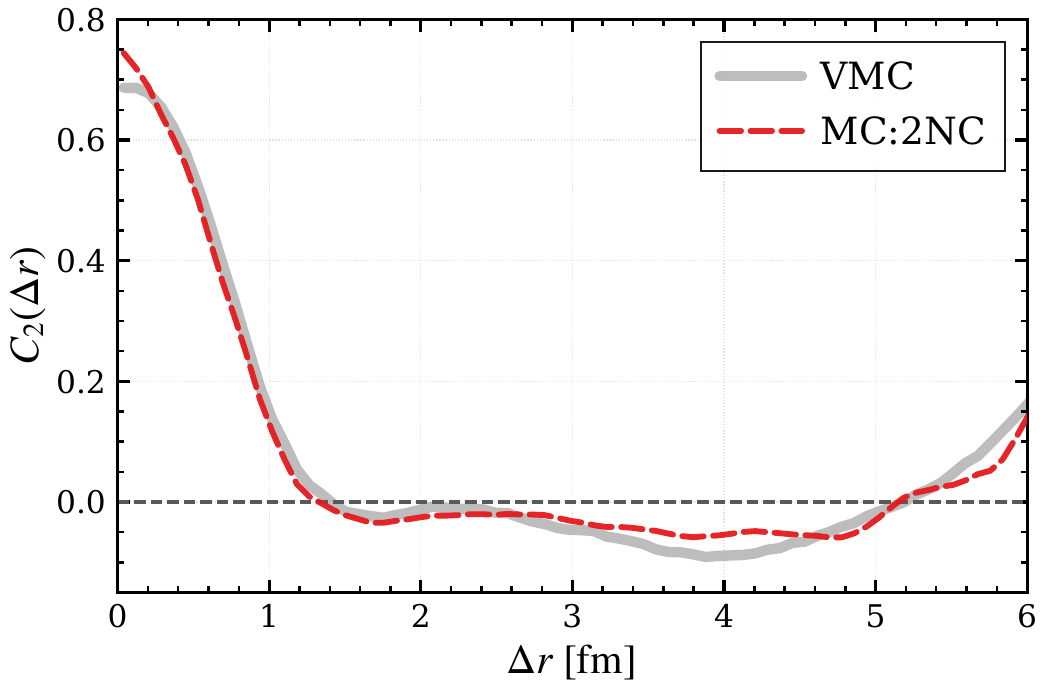}
    \caption{The distribution of $C_2(\Delta r_i)$ calculated from sampled data, while the grey line is from the ab-initio in  \cite{Loizides:2014vua}.}
    \label{fig:c2_correlation}

\end{figure}

\subsection{Other Model architecture}
To compare with the Transformer flow matching, other generative architectures were evaluated, including Normalizing Flows and Diffusion models.

\subsubsection{Normalizing Flow}
Normalizing Flow provides a particularly direct likelihood-based approach, since it defines an explicit and invertible mapping between the data distribution and a simple latent distribution. Let \(\mathbf{x} \in \mathbb{R}^{D}\) denote a nucleon configuration in the data space, and let \(\mathbf{z} \in \mathbb{R}^{D}\) denote the corresponding latent variable. A normalizing flow constructs an invertible transformation

\begin{equation}
\mathbf{z}=f_{\theta}(\mathbf{x}),
\end{equation}
where \(f_{\theta}\) is parameterized by neural networks. The latent variable is assumed to follow a simple prior distribution, usually a standard multivariate Gaussian,

\begin{equation}
\mathbf{z} \sim p_Z, 
\qquad 
p_Z(\mathbf{z})=\mathcal{N}(\mathbf{z};0,I).
\end{equation}

Because the transformation is invertible, the probability density of the original data sample \(\mathbf{x}\) can be evaluated using the change-of-variables formula,

\begin{equation}
p_{\theta}(\mathbf{x})
=
p_Z(f_{\theta}(\mathbf{x}))
\left|
\det
\frac{\partial f_{\theta}(\mathbf{x})}{\partial \mathbf{x}}
\right|.
\end{equation}
Taking the logarithm gives

\begin{equation}
\log p_{\theta}(\mathbf{x})
=
\log p_Z(f_{\theta}(\mathbf{x}))
+
\log
\left|
\det
\frac{\partial f_{\theta}(\mathbf{x})}{\partial \mathbf{x}}
\right|.
\end{equation}
The first term measures how likely the transformed variable \(\mathbf{z}=f_\theta(\mathbf{x})\) is under the standard Gaussian prior, while the second term accounts for the local volume expansion or compression induced by the transformation. Therefore, normalizing flow model does not merely generate samples; it also provides an explicit probability density for each configuration.

In this work, each nuclear configuration is represented as a 48-dimensional vector, corresponding to the three-dimensional coordinates of 16 nucleons,
\begin{equation}
\mathbf{x}=
(x_1,y_1,z_1,\ldots,x_{16},y_{16},z_{16})
\in \mathbb{R}^{48}.
\end{equation}
The goal of the model is to learn the high-dimensional joint distribution of these nucleon coordinates from the training samples. The flow is trained by maximum likelihood estimation. For a mini-batch of configurations \(\{x_i\}_{i=1}^{N}\), the training objective is the negative log-likelihood,

\begin{equation}
\mathcal{L}
=
-\frac{1}{N}
\sum_{i=1}^{N}
\log p_{\theta}(\mathbf{x}_i).
\end{equation}
Minimizing this loss is equivalent to maximizing the likelihood assigned by the model to the observed nucleon configurations. In practice, this encourages the learned distribution \(p_{\theta}(\mathbf{x})\) to place high probability density on physically relevant regions of configuration space.

The specific flow architecture used here is a Masked Autoregressive Flow (MAF). MAF is based on the autoregressive factorization of a high-dimensional probability density,

\begin{equation}
p(\mathbf{x})
=
\prod_{i=1}^{D}
p(x_i|\mathbf{x}_{<i}),
\end{equation}
where \(\mathbf{x}_{<i}=(x_1,\ldots,x_{i-1})\). In each autoregressive transformation, the \(i\)-th coordinate is transformed according to

\begin{equation}
z_i
=
\frac{x_i-\mu_i(\mathbf{x}_{<i})}{\sigma_i(\mathbf{x}_{<i})},
\end{equation}
where \(\mu_i\) and \(\sigma_i\) are neural-network outputs representing the conditional shift and scale parameters. The crucial constraint is that \(\mu_i\) and \(\sigma_i\) can depend only on the preceding coordinates \(\mathbf{x}_{<i}\), not on \(x_i\) or later coordinates. This dependency structure is enforced by masked neural networks.

This autoregressive construction makes the Jacobian matrix triangular, since \(z_i\) depends only on \(x_1,\ldots,x_i\). As a result, the determinant of the Jacobian is simply the product of its diagonal elements, rather than the determinant of a full dense matrix. If the scale is parameterized as \(\sigma_i=\exp(\alpha_i)\), then the log-determinant contribution of one MAF layer becomes

\begin{equation}
\log
\left|
\det
\frac{\partial z}{\partial \mathbf{x}}
\right|
=
-\sum_{i=1}^{D}\alpha_i.
\end{equation}
This makes likelihood evaluation computationally efficient while retaining a flexible nonlinear transformation.

For the present calculation, the MAF model was constructed with input dimension \(D=48\), hidden dimension 256, six stacked autoregressive flow layers, and two residual blocks per layer. Residual blocks were used to improve the stability and expressiveness of the neural transformation, while a small dropout probability of 0.05 and weight decay were introduced as regularization. The model was optimized using AdamW with an initial learning rate of \(10^{-3}\), together with cosine annealing of the learning rate. During training, gradients were clipped to a maximum norm of 1.0 to reduce numerical instabilities associated with the likelihood and Jacobian terms. The final objective minimized in the code is therefore

\begin{equation}
\mathcal{L}(\theta)
=
-\frac{1}{N}
\sum_{n=1}^{N}
\log p_{\theta}\left(\mathbf{x}^{(n)}\right),
\end{equation}

which corresponds exactly to the mini-batch estimate of the negative log-likelihood of the nucleon configurations under the learned MAF distribution.

\subsubsection{Diffusion model}

Diffusion models generate data by learning the reverse of a gradual noising process\cite{Ho:2020epu}. The model consists of two Markov processes: a fixed forward diffusion process, which progressively perturbs the data by adding Gaussian noise, and a learnable reverse process, which removes the noise step by step to recover samples from the target distribution.

Given a clean data sample $\mathbf{x}_0 \sim q(\mathbf{x}_0)$, the forward diffusion process is defined as

\begin{equation}
q(\mathbf{x}_{1:T}|\mathbf{x}_0)
=
\prod_{t=1}^{T}
q(\mathbf{x}_t|\mathbf{x}_{t-1}),
\end{equation}

where each transition is a Gaussian distribution,

\begin{equation}
q(\mathbf{x}_t|\mathbf{x}_{t-1})
=
\mathcal{N}
\left(
\mathbf{x}_t;
\sqrt{1-\beta_t}\,\mathbf{x}_{t-1},
\beta_t \mathbf{I}
\right).
\end{equation}

Here, $\{\beta_t\}_{t=1}^{T}$ is a predefined variance schedule that controls the noise level at each diffusion step. Defining

\begin{equation}
\alpha_t = 1-\beta_t,
\qquad
\bar{\alpha}_t = \prod_{s=1}^{t}\alpha_s,
\end{equation}

the noisy sample at timestep $t$ can be obtained directly from $\mathbf{x}_0$ as

\begin{equation}
\mathbf{x}_t
=
\sqrt{\bar{\alpha}_t}\,\mathbf{x}_0
+
\sqrt{1-\bar{\alpha}_t}\,\boldsymbol{\epsilon},
\qquad
\boldsymbol{\epsilon}
\sim
\mathcal{N}(\mathbf{0},\mathbf{I}).
\end{equation}

This closed-form expression shows that $\mathbf{x}_t$ is a linear combination of the original clean sample and Gaussian noise. As $t$ increases, $\bar{\alpha}_t$ decreases, and the clean data signal is gradually destroyed.

The reverse process is modeled as a learnable Markov chain,

\begin{equation}
p_\theta(\mathbf{x}_{t-1}|\mathbf{x}_t)
=
\mathcal{N}
\left(
\mathbf{x}_{t-1};
\boldsymbol{\mu}_\theta(\mathbf{x}_t,t),
\sigma_t^2 \mathbf{I}
\right).
\end{equation}

Following the standard DDPM formulation, the neural network predicts the Gaussian noise added during the forward diffusion process. The training objective is

\begin{equation}
\mathcal{L}(\theta)
=
\mathbb{E}_{t,\mathbf{x}_0,\boldsymbol{\epsilon}}
\left[
\left\|
\boldsymbol{\epsilon}
-
\boldsymbol{\epsilon}_\theta
\left(
\sqrt{\bar{\alpha}_t}\mathbf{x}_0
+
\sqrt{1-\bar{\alpha}_t}\boldsymbol{\epsilon},
t
\right)
\right\|^2
\right].
\end{equation}

$t$ is uniformly sampled from $\{1,\dots,T\}$, $\mathbf{x}_0$ is sampled from the training dataset, and $\boldsymbol{\epsilon}\sim\mathcal{N}(\mathbf{0},\mathbf{I})$.

After training, new samples are generated by running the learned reverse denoising process. We first sample
\begin{equation}
\mathbf{x}_T \sim \mathcal{N}(\mathbf{0},\mathbf{I}),
\end{equation}
and then iteratively denoise it from \(t=T\) to \(t=1\). At each step, the trained network predicts the noise \(\boldsymbol{\epsilon}_\theta(\mathbf{x}_t,t)\), which determines the reverse mean
\begin{equation}
\boldsymbol{\mu}_\theta(\mathbf{x}_t,t)
=
\frac{1}{\sqrt{\alpha_t}}
\left(
\mathbf{x}_t
-
\frac{\beta_t}{\sqrt{1-\bar{\alpha}_t}}
\boldsymbol{\epsilon}_\theta(\mathbf{x}_t,t)
\right).
\end{equation}
The next denoised state is sampled according to
\begin{equation}
\mathbf{x}_{t-1}
=
\boldsymbol{\mu}_\theta(\mathbf{x}_t,t)
+
\sigma_t \mathbf{z},
\qquad
\mathbf{z}\sim\mathcal{N}(\mathbf{0},\mathbf{I}),
\end{equation}
with \(\mathbf{z}=\mathbf{0}\) at the final step. After all reverse steps,  we obtain \(\mathbf{x}_0\).

In our implementation, each $^{16}\mathrm{O}$ nuclear configuration is represented as a fixed-dimensional vector $\mathbf{x}_0 \in \mathbb{R}^{48}$, corresponding to the three-dimensional coordinates of 16 nucleons. The noise prediction network $\boldsymbol{\epsilon}_\theta$ is implemented as a fully connected multilayer perceptron (MLP). The diffusion timestep $t$ is first transformed into a time embedding through a small MLP,

\begin{equation}
t \rightarrow \mathrm{MLP}_t(t) \in \mathbb{R}^{256}.
\end{equation}

This time embedding is concatenated with the noisy configuration $\mathbf{x}_t$, and the resulting vector is passed through three hidden fully connected layers with 512 neurons and SiLU activation functions. The final layer outputs a vector in $\mathbb{R}^{48}$, representing the predicted noise.

We use the \texttt{DDPMScheduler} provided by the Hugging Face \texttt{diffusers} library with $T=1000$ diffusion timesteps and a linear noise schedule. During training, a random timestep $t$ is sampled for each mini-batch, Gaussian noise $\boldsymbol{\epsilon}$ is added to the clean configuration using the scheduler, and the network is trained to predict the added noise. The loss function is the mean-squared error (MSE) between the true noise $\boldsymbol{\epsilon}$ and the predicted noise $\boldsymbol{\epsilon}_\theta(\mathbf{x}_t,t)$. The model is optimized using the AdamW optimizer with a learning rate of $10^{-4}$ and a batch size of 64.

\subsection{Calculation of Nuclear Correlation Observables}

We evaluate four generative architectures---normalizing flows, diffusion models, Native flow matching, and Transformer flow matching---on their ability to reproduce the correlated nucleon configurations of the $^{16}$O nucleus. Three physical observables, corresponding to one-, two-, and three-nucleon spatial structures, are considered.

\textbf{1.Single-nucleon probability density $\rho(r)$.}
For each nucleon at position $\mathbf{r}_i$, its radial distance from the nuclear center is given by $r_i=|\mathbf{r}_i|$. The radial coordinates are binned into concentric spherical shells, and the normalized number of nucleons in each bin is divided by the corresponding shell volume
$    \frac{4\pi}{3} \left(r_{b+1}^3-r_b^3\right).$
The resulting $\rho(r)$ represents the normalized three-dimensional one-body density,
\begin{align}
    \int \rho(r)\,d^3r = 1,
\end{align}

and is used to evaluate whether the generated configurations reproduce the overall radial structure of the nucleus.

\textbf{2.Two-nucleon relative-distance density $\rho(\Delta r)$.}
For each configuration, the relative distance between every unordered nucleon pair is calculated as
\begin{align}
    \Delta r_{ij}=|\mathbf{r}_i-\mathbf{r}_j|,
\end{align}
yielding $A(A-1)/2$ pairwise distances for a configuration containing $A$ nucleons. The pairwise distances are then binned into spherical shells in relative-coordinate space. The number of pairs in each bin is normalized by the total number of pairs and divided by the corresponding shell volume, following the same volume-normalization procedure used for the single-nucleon radial density $\rho(r)$. The distribution \( \rho(\Delta r) \) probes two-body spatial correlations by considering pairwise distances between nucleons.

\textbf{3.Three-nucleon midpoint density
$\rho(x_{\mathrm{mid}}\mid \Delta r_{ij}\in I)$.}
To evaluate three-nucleon spatial correlations, we use the same
pair--midpoint representation introduced in the data-sampling procedure.
For each unordered nucleon triplet $(i,j,k)$, all three choices of
reference pair and remaining nucleon are considered. The separation of
the reference pair $(i,j)$ is denoted by
$x_{\mathrm{side}}\equiv \Delta r_{ij}
=|\mathbf{r}_i-\mathbf{r}_j|$.
Reference pairs are grouped into intervals $I$ according to
$\Delta r_{ij}$, and the corresponding midpoint distances
$x_{\mathrm{mid}}$ are accumulated within each interval.

After normalization by the corresponding spherical-shell volume, the
conditional density
\begin{align}
    \rho(x_{\mathrm{mid}}\mid \Delta r_{ij}\in I)
\end{align}
characterizes how the spatial distribution of the third nucleon depends
on the separation of the reference pair. It therefore provides an
observable sensitive to three-nucleon spatial correlations beyond the
one-body density $\rho(r)$ and the two-nucleon relative-distance density
$\rho(\Delta r)$.

\end{document}